\documentclass[conference]{IEEEtran}
\ifCLASSINFOpdf
\else
\fi
\usepackage{amsthm,amssymb,graphicx,amsmath,bm,color,amsfonts}
\usepackage{cite}
\usepackage[ruled,linesnumbered]{algorithm2e}

\DeclareMathOperator*{\argmax}{arg\,max}
\DeclareMathOperator{\Tr}{Tr}
\newcommand{\herm}{^{\mathsf{H}}}
\newcommand{\tran}{^{\mathsf{T}}}
\newcommand{\CN}{\mathcal{CN}}
\renewcommand{\Re}{\operatorname{Re}}
\renewcommand{\Im}{\operatorname{Im}}
\def\figref#1{Fig.\,\ref{#1}}

\newcommand{\bd}{B^{\mathrm{d}}}
\newcommand{\br}{B^{\mathrm{r}}}
\newcommand{\bph}{B^{\mathrm{ph}}}
\newcommand{\bam}{B^{\mathrm{am}}}
\newcommand{\qd}{q^{\mathrm{d}}}
\newcommand{\qr}{q^{\mathrm{r}}}
\newcommand{\qph}{q^{\mathrm{ph}}}
\newcommand{\qam}{q^{\mathrm{am}}}

\usepackage{url}
\begin{document}
	\pagenumbering{gobble}
	\graphicspath{{./figures/}}
	
	\title{
	Rethinking Deep Learning for FDD Massive MIMO: Interpretable Feedback and Precoding
	}
	
	\author{
		\IEEEauthorblockN{Yongqiang Zhang\IEEEauthorrefmark{1} and Qurrat-Ul-Ain Nadeem\IEEEauthorrefmark{1}\IEEEauthorrefmark{2}\IEEEauthorrefmark{3}}
		\IEEEauthorblockA{\IEEEauthorrefmark{1}Engineering Division, New York University Abu Dhabi (NYUAD), Abu Dhabi, UAE}
		\IEEEauthorblockA{\IEEEauthorrefmark{2}New York University (NYU) Tandon School of Engineering, New York, USA}
		\IEEEauthorblockA{\IEEEauthorrefmark{3}NYUAD Wireless Center, NYUAD Research Institute, Abu Dhabi, UAE}
		\IEEEauthorblockA{Email: \{yz12825, qurrat.nadeem\}@nyu.edu}
	}
	
	\maketitle
	
	\begin{abstract}
		Multiuser precoding in frequency-division duplexing (FDD) massive multiple-input multiple-output (MIMO) systems relies on channel information inferred from a short downlink training sequence and conveyed using a limited number of feedback bits.
		While end-to-end deep learning designs are the state of the art for this problem, their discrete feedback representations rely on learning mechanisms originally developed for other machine-learning tasks. 
		In doing so, they do not explicitly exploit established results on finite-rate feedback and multiuser precoding. 
		In this paper, we introduce a feedback and precoding scheme that builds on classical finite-rate feedback and precoding principles, while using deep learning selectively where mathematical model-based methods are limited.
		At each user, a deep neural network (DNN) extracts an initial channel direction from the received pilots, while mathematical model-based processing determines a refinement direction along with its relative amplitude and phase. Their quantization indices form the feedback report. From these indices, the base station (BS) constructs a channel proxy, computes a regularized zero-forcing (RZF) precoder in closed form, and uses a second DNN to learn a residual correction. The two DNNs are trained with separate loss functions, avoiding the need to propagate surrogate gradients through the discrete feedback bits.
		Simulation results show that the proposed scheme consistently outperforms the end-to-end deep learning-based designs across all considered feedback budgets and signal-to-noise ratios (SNRs), with the largest gains when the feedback budget is small and the SNR is high.
	\end{abstract}

\section{Introduction}
Massive multiple-input multiple-output (MIMO) systems serve several users on the same time-frequency resource by spatial multiplexing.
Their performance rests on the channel state information at the transmitter (CSIT)~ \cite{Marzetta2010}.
{
In frequency-division duplexing (FDD) systems, the base station (BS) cannot infer the downlink channels from uplink transmissions by channel reciprocity, so the users have to estimate their channels from downlink pilots and feed the estimates back over a rate-limited uplink~\cite{Love2008,Caire2010}.
In classical designs, each user estimates its channel from the pilots by a mathematical model-based estimator, such as the least-squares (LS) estimator, and feeds back a quantized version of the channel direction~\cite{Jindal2006,Love2003,Yoo2007}.
From the fed-back channel directions, the BS then computes a closed-form precoder, such as the regularized zero-forcing (RZF) precoder, to suppress the multiuser interference~\cite{Peel2005}.
However, since the training length and the number of feedback bits required by the classical designs studied in~\cite{Love2008,Jindal2006,Caire2010} to achieve the desired performance grow with the number of BS antennas, their overhead becomes prohibitive as antenna arrays become increasingly large~\cite{Choi2014,Wang2024}.
This motivates FDD designs with training and feedback overhead far below the number of BS antennas.}

Recently, deep learning-based designs have been proposed for this problem.
Deep neural networks (DNNs) were first applied to compress the channel for its reconstruction at the BS~\cite{Wen2018,Mashhadi2021}, and then to the precoding task itself.
In~\cite{Sohrabi2021}, the pilots, the feedback functions of the users, and the precoder at the BS are jointly trained in an end-to-end manner so as to maximize the sum rate.
This design was extended with variable-length feedback in~\cite{Carpi2023} and with vector quantization in~\cite{Chen2026a}.
When both the pilots and the feedback bits are few, these end-to-end designs outperform the classical approach by a wide margin~\cite{Sohrabi2021,Carpi2023,Chen2026a}.
However, their key components are borrowed from other domains of machine learning.
Since the feedback bits come from a discrete layer, these designs are trained through a surrogate gradient.
In~\cite{Sohrabi2021}, this gradient is provided by the annealed sigmoid-adjusted (ASA) straight-through (ST) estimator, which was developed for hierarchical multiscale recurrent neural networks~\cite{Chung2017}.
The extensions in~\cite{Carpi2023} and~\cite{Chen2026a} instead adopt the additive-noise relaxation from learned image compression and the vector-quantized variational autoencoder (VQ-VAE) from generative modeling, respectively~\cite{Balle2017, Oord2017}.
In these designs, the feedback bits are generated from a learned discrete representation through end-to-end learning, rather than being explicitly structured according to established finite-rate feedback principles~\cite{Love2008,Caire2010,Jindal2006}.

We argue that directly transferring techniques from other machine-learning domains may not be the most effective approach to the FDD precoding problem, for the following reasons.
The techniques underlying the aforementioned studies were originally developed for tasks such as image compression, generative modeling, and machine translation~\cite{Balle2017,Oord2017,Vaswani2017}, in which the learned representations are often high-dimensional and are not assigned an explicit physical interpretation.
By contrast, an FDD feedback report contains only a limited number of bits per user, so the available feedback budget must efficiently convey the channel information relevant to precoding.
In addition, learning these bits end to end couples the DNNs at the users to the precoder at the BS through an approximate gradient.
Deep learning is particularly valuable where classical processing is weakest, such as when the number of pilots is smaller than the number of antennas and when the precoder must account for the resulting CSIT error.
We therefore take the position that the two approaches should be combined.
In this paper, we revisit the multiuser precoding problem of FDD massive MIMO systems with a short training length and a small number of feedback bits.
We combine classical signal processing and deep learning in a feedback and precoding scheme in which the feedback bits have a physical meaning.
The main contributions of this paper are summarized as follows:
\begin{itemize}
	\item We propose a feedback structure in which each user reports quantization indices for a dominant channel direction, a refinement direction, and the relative amplitude and phase of the refinement component.
	These quantities are selected specifically for the precoding task, giving the feedback representation a direct physical interpretation.
	Using these indices, the BS constructs a channel proxy and computes the RZF precoder in closed form.
	\item We confine deep learning to the two operations in which classical processing is at its weakest.
	A DNN at each user provides a candidate direction from the received pilots.
	The remaining feedback quantities are obtained through a grid search, regularized LS estimation, role assignment, and quantization.
	At the BS, a second DNN learns a residual correction to the RZF precoder to account for the CSIT error.
	The DNNs at the users and at the BS are trained simultaneously with separate loss functions, so that no gradient has to pass through the feedback bits.
	\item Simulation results in the setup of \cite{Sohrabi2021,Carpi2023,Chen2026a} show that the proposed scheme outperforms the end-to-end designs for every considered feedback budget and signal-to-noise ratio (SNR).
	Its gain is largest when the feedback budget is small and the SNR is high, a regime in which CSIT is both limited and especially consequential.
	With 5 feedback bits per user, the sum rate of the proposed scheme is more than 12\% higher than that of the best end-to-end design.
	At an SNR of 30~dB, it reaches about 90\% of the sum rate with perfect CSIT.
\end{itemize}

\textit{Notation:} Boldface lowercase and uppercase letters denote column vectors and matrices, respectively.
$(\cdot)\tran$, $(\cdot)\herm$, and $(\cdot)^{-1}$ denote the transpose, the conjugate transpose, and the inverse, respectively.
$\mathbf{I}_N$ is the $N \times N$ identity matrix, $\|\cdot\|_2$ and $\|\cdot\|_F$ are the Euclidean norm and the Frobenius norm, $\Tr(\cdot)$ is the trace, $j=\sqrt{-1}$ is the imaginary unit, and $|\cdot|$ and $\angle(\cdot) \in [-\pi,\pi)$ are the modulus and the argument of a complex number, with $\angle 0 = 0$.
$\Re(\cdot)$ and $\Im(\cdot)$ are the real and imaginary parts, and $\mathbf{x} \sim \CN(\mathbf{m}, \mathbf{C})$ means that $\mathbf{x}$ is a circularly symmetric complex Gaussian random vector with mean $\mathbf{m}$ and covariance matrix $\mathbf{C}$.
$\mathbb{E}[\cdot]$ is the expectation, $\lfloor\cdot\rfloor$ is the floor function,  and $\mathbb{C}$ and $\mathbb{R}$ are the sets of complex and real numbers.

\section{System Model and Problem Formulation}\label{sec:system}

We consider an FDD massive MIMO system with one BS equipped with an $M$-element half-wavelength-spaced uniform linear array (ULA) and $K \le M$ single-antenna users.
For the downlink data transmission, the BS transmits the linearly precoded signal $\mathbf{V}\mathbf{s}$.
Here, $\mathbf{V} = [\mathbf{v}_1, \dots, \mathbf{v}_K] \in \mathbb{C}^{M \times K}$ is the precoding matrix, whose $k$-th column is the precoding vector of user $k$, and it satisfies the transmit power constraint $\Tr(\mathbf{V}\mathbf{V}\herm) \le P$.
The vector $\mathbf{s} = [s_1, \dots, s_K]\tran$ collects the data symbols of the $K$ users and satisfies $\mathbb{E}[\mathbf{s}\mathbf{s}\herm] = \mathbf{I}_K$.
The received signal of user $k$ is
\begin{align}\label{eq:rx}
	y_k = \mathbf{h}_k\herm \mathbf{v}_k s_k + \sum_{k' \ne k} \mathbf{h}_k\herm \mathbf{v}_{k'} s_{k'} + n_k,
\end{align}
where $\mathbf{h}_k \in \mathbb{C}^{M}$ is the channel from the BS to user $k$ and $n_k \sim \CN(0, \sigma^2)$ is the additive noise.
The achievable rate of user $k$ is
\begin{align}\label{eq:rate}
	R_k = \log_2\!\left(1 + \frac{|\mathbf{h}_k\herm \mathbf{v}_k|^2}{\sum_{k' \ne k} |\mathbf{h}_k\herm \mathbf{v}_{k'}|^2 + \sigma^2}\right).
\end{align}

Owing to the lack of channel reciprocity in FDD systems, the BS cannot infer $\mathbf{h}_k$ from uplink transmissions.
The CSIT is therefore acquired through downlink training and uplink feedback before the data transmission.
During downlink training stage, the BS transmits a pilot signal $\mathbf{X} = [\mathbf{x}_1, \dots, \mathbf{x}_L] \in \mathbb{C}^{M \times L}$ over $L$ channel uses, where the $\ell$-th pilot vector satisfies the power constraint $\|\mathbf{x}_\ell\|_2^2 \le P$.
The pilot signal is fixed in advance and known to the BS and to all users.
The pilot signal received by user $k$ during downlink training is
\begin{align}\label{eq:train}
	\mathbf{y}_k = \mathbf{X}\herm \mathbf{h}_k + \mathbf{n}_k,
\end{align}
where $\mathbf{n}_k \sim \CN(\mathbf{0}, \sigma^2 \mathbf{I}_L)$ is the additive noise.
We focus on the regime $L \ll M$, in which the training overhead is small compared with the number of BS antennas.
In this regime, \eqref{eq:train} is an underdetermined observation of $\mathbf{h}_k$, and the users cannot recover $\mathbf{h}_k$ from \eqref{eq:train} without prior knowledge of its structure.

In the uplink feedback phase, user $k$ encodes its observation into a $B$-bit report and sends the report to the BS.
The $B$-bit feedback message of user $k$ is generated as
\begin{align}\label{eq:feedback}
	\mathbf{b}_k = \mathcal{F}_k(\mathbf{y}_k),
\end{align}
where $\mathcal{F}_k$ denotes the feedback function of user $k$.

The precoding matrix for the data transmission is determined at the BS from the $K$ feedback messages as
\begin{align}\label{eq:precoder}
	\mathbf{V} = \mathcal{P}(\mathbf{b}_1, \dots, \mathbf{b}_K),
\end{align}
where $\mathcal{P}$ denotes the precoding function.

A finite-rate feedback precoding scheme is specified by the pilot signal $\mathbf{X}$, the feedback functions $\{\mathcal{F}_k\}_{k=1}^{K}$, and the precoding function $\mathcal{P}$.
It is designed to maximize the sum rate, and the design problem is formulated as
\begin{subequations}\label{eq:problem}
	\begin{align}
		\max_{\mathbf{X},\, \{\mathcal{F}_k\}_{k=1}^{K},\, \mathcal{P}} \quad & \sum_{k=1}^{K} R_k \label{eq:obj} \\
		\text{s.t.} \qquad\quad~ & \|\mathbf{x}_\ell\|_2^2 \le P, \quad \ell = 1, \dots, L, \label{eq:c1} \\
		& \Tr(\mathbf{V}\mathbf{V}\herm) \le P. \label{eq:c2}
	\end{align}
\end{subequations}

\section{Proposed Framework}\label{sec:method}

In this section, we present the proposed scheme.
Unlike the end-to-end designs in~\cite{Sohrabi2021,Carpi2023,Chen2026a}, the proposed scheme combines the learning capability of DNNs with well-established methods such as LS estimation and RZF precoding.
Each user feeds back the quantization indices of a few physical quantities, and the BS converts them into a channel proxy and an RZF precoder.
DNNs are used only to search for a candidate direction at each user and to correct the RZF precoder at the BS.
The feedback structure, the pilot signal design, the feedback scheme at the user, the precoding scheme at the BS, and the learning strategy are described in the following subsections.

\subsection{Coarse-and-Refined Feedback Structure}\label{sec:structure}
In the classical finite-rate feedback method of~\cite{Jindal2006}, each user feeds back a quantized version of its channel direction $\mathbf h_k/\|\mathbf h_k\|_2$.
Motivated by this idea, we adopt a coarse-and-refined representation of the channel direction and define the channel proxy of user $k$ at the BS as
\begin{align}\label{eq:proxy}
	\hat{\mathbf{h}}_k = \frac{\mathbf{a}(\bar{\theta}^{\mathrm{d}}_k) + \bar{\rho}_k\, \mathbf{a}(\bar{\theta}^{\mathrm{r}}_k)}{\big\|\mathbf{a}(\bar{\theta}^{\mathrm{d}}_k) + \bar{\rho}_k\, \mathbf{a}(\bar{\theta}^{\mathrm{r}}_k)\big\|_2},
\end{align}
where $\mathbf{a}(\theta) = [1, e^{j\pi\sin\theta}, \dots, e^{j\pi(M-1)\sin\theta}]\tran$ denotes the array response vector of the ULA at the BS in the direction $\theta$, and $\bar{\theta}^{\mathrm{d}}_k$ and $\bar{\theta}^{\mathrm{r}}_k$ are the quantized dominant and refinement directions of user $k$.
The quantized relative gain $\bar{\rho}_k$ is the complex weight of $\mathbf{a}(\bar{\theta}^{\mathrm{r}}_k)$ relative to that of $\mathbf{a}(\bar{\theta}^{\mathrm{d}}_k)$.
The dominant component $\mathbf{a}(\bar{\theta}^{\mathrm{d}}_k)$ forms the coarse level of the representation, and the refinement component $\bar{\rho}_k\, \mathbf{a}(\bar{\theta}^{\mathrm{r}}_k)$ provides its refinement.

The channel proxy in \eqref{eq:proxy} is determined by the three quantized values $\bar{\theta}^{\mathrm{d}}_k$, $\bar{\theta}^{\mathrm{r}}_k$, and $\bar{\rho}_k$.
User $k$ conveys them by four indices $\qd_k \in \{0, \dots, 2^{\bd}-1\}$, $\qr_k \in \{0, \dots, 2^{\br}-1\}$, $\qph_k \in \{0, \dots, 2^{\bph}-1\}$, and $\qam_k \in \{0, \dots, 2^{\bam}-1\}$, i.e., by $\bd$, $\br$, $\bph$, and $\bam$ bits that encode the dominant direction, the refinement direction, the relative phase, and the relative amplitude, respectively.
The feedback message $\mathbf{b}_k$ in \eqref{eq:feedback} is the concatenation of these $\bd + \br + \bph + \bam = B$ bits.
{The quantized dominant and refinement directions $\bar{\theta}^{\mathrm{d}}_k$ and $\bar{\theta}^{\mathrm{r}}_k$ have $2^{\bd}$ and $2^{\br}$ quantization levels in $[-\theta_{\max}, \theta_{\max}]$, respectively, where $\theta_{\max}$ is the maximum angle of departure.
We express $\bar{\rho}_k$ in polar form as $\bar{\rho}_k = |\bar{\rho}_k|\, \exp(j\angle\bar{\rho}_k)$.
Its relative phase $\angle\bar{\rho}_k$ and relative amplitude $|\bar{\rho}_k|$ have $2^{\bph}$ and $2^{\bam}$ quantization levels in $[-\pi,\pi)$ and $[\exp(A_{\min}), \exp(A_{\max})]$, respectively.
With midpoint reconstruction, the quantized values are obtained from the four indices as
\begin{align}\label{eq:deq}
	\bar{\theta}^{\mathrm{d}}_k &= \arcsin\!\Big(\big(2\qd_k + 1 - 2^{\bd}\big)\, 2^{-\bd} \sin\theta_{\max}\Big), \nonumber \\
	\bar{\theta}^{\mathrm{r}}_k &= \arcsin\!\Big(\big(2\qr_k + 1 - 2^{\br}\big)\, 2^{-\br} \sin\theta_{\max}\Big), \nonumber \\
	\angle\bar{\rho}_k &= \big(2\qph_k + 1 - 2^{\bph}\big)\, 2^{-\bph}\, \pi, \nonumber \\
	|\bar{\rho}_k| &= \exp\!\Big(A_{\min} + (2\qam_k + 1)\, 2^{-(\bam+1)} (A_{\max} - A_{\min})\Big).
\end{align}}

\subsection{Pilot Signal Design}\label{sec:pilots}
As in \cite{Sohrabi2021,Carpi2023,Chen2026a}, the pilot signal $\mathbf{X}$ is modeled as a linear layer without bias, whose weights are the real and imaginary parts of the $L$ pilot vectors.
Each pilot vector is normalized to have power $P$ in every forward pass, so that~\eqref{eq:c1} holds with equality.
The pilot signal is learned in a data-driven manner through the loss function in Section~\ref{sec:training}, and it is then fixed after training.

\subsection{Feedback Scheme at the User}\label{sec:user}
Instead of using a single DNN to map $\mathbf y_k$ in~\eqref{eq:train} to the four indices, we implement the feedback function of user $k$, i.e., $\mathcal F_k$, in two stages.
The first stage uses a DNN to provide an initial candidate direction.
The second stage searches for a refinement candidate, jointly estimates the complex gains associated with the initial and refinement candidate directions using regularized LS, assigns the dominant and refinement roles, and quantizes the resulting quantities. 

\subsubsection{Learning-Based Direction Estimation}\label{sec:learn}
The first stage selects one of $G$ candidate directions, and the $i$-th candidate direction is given by $\vartheta_i = \arcsin\!\left(\frac{2i - 1 - G}{G}\sin\theta_{\max}\right)$, $i = 1, \dots, G$.
To select one of the $G$ candidate directions, user $k$ employs a fully connected DNN $f_{\psi_k}$ parameterized by $\psi_k$, whose input is $[\Re(\mathbf{y}_k)\tran, \Im(\mathbf{y}_k)\tran]\tran \in \mathbb{R}^{2L}$ and whose output layer has $2M-1$ neurons.
Its outputs are denoted by $u_{0,k}$ and $\{\Re(u_{n,k}), \Im(u_{n,k})\}_{n=1}^{M-1}$, and the score of the $i$-th candidate direction is computed from them as
\begin{align}\label{eq:score}
	U_k(\vartheta_i) = u_{0,k} + 2 \sum_{n=1}^{M-1} \Re\!\big(u_{n,k}\, e^{j\pi n \sin\vartheta_i}\big),
\end{align}
which is a fixed linear map from the $2M-1$ outputs to the $G$ scores and involves no trainable parameter.
This score indicates, on a logarithmic scale, the power that user $k$ would receive from a beam steered toward $\vartheta_i$, i.e., the beamforming gain of user $k$ in this direction.
Only $\mathbf{y}_k$ is used to compute the scores.
In this context, the learned candidate direction is the candidate with the largest score and is given by
\begin{align}\label{eq:peak}
	\hat{\theta}_{k} = \vartheta_{i_k}, \qquad i_k = \argmax_{i}\, U_k(\vartheta_i).
\end{align}

\subsubsection{LS Computation of the Refinement Level}\label{sec:refine}
The relative gain has a phase, which the real-valued scores in \eqref{eq:score} do not provide.
Hence, given the learned candidate $\hat{\theta}_k$, the second stage computes the refinement level from $\mathbf{y}_k$ by LS estimation.
In \eqref{eq:train}, a channel component with array response $\mathbf{a}(\theta)$ contributes $\mathbf{d}(\theta) = \mathbf{X}\herm \mathbf{a}(\theta) \in \mathbb{C}^{L}$ to the received pilot signal.
Following the principle of orthogonal matching pursuit~(OMP)~\cite{Tropp2007}, the second candidate direction is identified from the residual obtained after fitting $\mathbf{d}(\hat{\theta}_k)$ to $\mathbf{y}_k$.
This residual is given by
\begin{align}\label{eq:remainder}
	\mathbf{e}_{k} = \mathbf{y}_k - \frac{\mathbf{d}(\hat{\theta}_k)\herm \mathbf{y}_k}{\|\mathbf{d}(\hat{\theta}_k)\|_2^2 + \sigma^2}\, \mathbf{d}(\hat{\theta}_k),
\end{align}
where\rule{0pt}{14pt} the subtracted term is the regularized LS fit of $\mathbf{d}(\hat{\theta}_k)$ to $\mathbf{y}_k$.
The second candidate direction is the candidate that best matches $\mathbf{e}_k$ and is given by
\begin{align}\label{eq:omp}
	\hat{\theta}'_{k} = \vartheta_{i'_k}, \qquad i'_{k} = \argmax_{i}\, \frac{|\mathbf{d}(\vartheta_i)\herm \mathbf{e}_{k}|^2}{\|\mathbf{d}(\vartheta_i)\|_2^2 + \sigma^2}.
\end{align}

The received pilot signal is approximated as a linear combination of the responses corresponding to the two candidate directions, with complex coefficients $c_k$ and $c'_k$. 
Since these responses are, in general, not orthogonal, the coefficients are jointly estimated using regularized LS as 
\begin{align}\label{eq:fit}
	[c_{k}, c'_{k}]\tran = \big(\mathbf{D}_{k}\herm \mathbf{D}_{k} + \sigma^2 \mathbf{I}_{2}\big)^{-1} \mathbf{D}_{k}\herm \mathbf{y}_k,
\end{align}
where $\mathbf{D}_{k} = [\mathbf{d}(\hat{\theta}_k), \mathbf{d}(\hat{\theta}'_k)]$.

Between the two candidates $\hat{\theta}_k$ and $\hat{\theta}'_k$, the one with the larger coefficient magnitude is selected as the dominant direction, while the other is selected as the refinement direction.
Accordingly, the estimated relative gain $\hat{\rho}_k$ is defined as the ratio of the refinement coefficient to the dominant coefficient. 
The resulting estimates of user $k$ are given by
\begin{align}
	(\hat{\theta}^{\mathrm{d}}_k,\hat{\theta}^{\mathrm{r}}_k,\hat{\rho}_k)
	= \begin{cases}
		(\hat{\theta}_k,\hat{\theta}'_k,c'_k/c_k), & |c_k| \ge |c'_k|,\ c_k \ne 0, \\
		(\hat{\theta}'_k,\hat{\theta}_k,c_k/c'_k), & |c'_k| > |c_k|, \\
		(\hat{\theta}_k,\hat{\theta}'_k,0), & c_k=c'_k=0.
	\end{cases}.
\end{align}

{To satisfy the range constraint of the relative amplitude in \eqref{eq:deq}, $|\hat{\rho}_k|$ is clipped to $[\exp(A_{\min}),\exp(A_{\max})]$ before quantization. 
The four indices are then obtained as}
\begin{align}\label{eq:indices}
	\qd_k
	&= \Big\lfloor
	2^{\bd}\,
	\frac{\sin\hat{\theta}^{\mathrm{d}}_k+\sin\theta_{\max}}
	{2\sin\theta_{\max}}
	\Big\rfloor, \nonumber \\
	\qr_k
	&= \Big\lfloor
	2^{\br}\,
	\frac{\sin\hat{\theta}^{\mathrm{r}}_k+\sin\theta_{\max}}
	{2\sin\theta_{\max}}
	\Big\rfloor, \nonumber \\
	\qph_k
	&= \Big\lfloor
	2^{\bph}\,
	\frac{\angle\hat{\rho}_k+\pi}{2\pi}
	\Big\rfloor, \nonumber \\
	\qam_k
	&= \Big\lfloor
	2^{\bam}\,
	\frac{\ln|\hat{\rho}_k|-A_{\min}}
	{A_{\max}-A_{\min}}
	\Big\rfloor.
\end{align}

\subsection{Precoding Scheme at the BS}\label{sec:bs}
The precoding function $\mathcal{P}$ in \eqref{eq:precoder} maps the $K$ feedback messages to the precoding matrix.
From each feedback message $\mathbf{b}_k$, the BS first reconstructs the quantized parameters using \eqref{eq:deq} and builds the channel proxy $\hat{\mathbf h}_k$ in \eqref{eq:proxy}.
It then computes a base RZF precoder from the channel proxies and refines it through a learning-based residual correction, as described below. 

\subsubsection{RZF Precoding on the Channel Proxies}
The base precoder is the RZF precoder \cite{Peel2005} computed from the channel proxies and is given by
\begin{align}\label{eq:rzf}
	\mathbf{V}_{\mathrm{RZF}} = \sqrt{P}\, \frac{\hat{\mathbf{H}} \big(\hat{\mathbf{H}}\herm \hat{\mathbf{H}} + \beta \mathbf{I}_K\big)^{-1}}{\big\|\hat{\mathbf{H}} \big(\hat{\mathbf{H}}\herm \hat{\mathbf{H}} + \beta \mathbf{I}_K\big)^{-1}\big\|_F},
\end{align}
where $\hat{\mathbf{H}} = [\hat{\mathbf{h}}_1, \dots, \hat{\mathbf{h}}_K]$ and $\beta > 0$ is the regularization parameter.
This precoder balances the desired signal against the multiuser interference for the given channel proxies.
However, since the channel proxies provide only an approximate representation of the true channels, the resulting RZF precoder may be further improved. 
We therefore use a DNN to learn a residual correction to the RZF precoder.

\subsubsection{Learning-Based Residual Correction}
Unlike the designs in~\cite{Sohrabi2021,Carpi2023,Chen2026a}, in which a BS-side DNN learns the entire mapping from the feedback messages to the precoding matrix, we use a fully connected DNN $g_\phi$ to learn a residual correction to the base precoder in~\eqref{eq:rzf}.
The DNN $g_{\phi}$ takes the real and imaginary parts of $\hat{\mathbf{H}}$ and $\mathbf{V}_{\mathrm{RZF}}$ as its input and generates the correction $\Delta\mathbf{V} = g_{\phi}(\hat{\mathbf{H}}, \mathbf{V}_{\mathrm{RZF}}) \in \mathbb{C}^{M \times K}$.
The precoding matrix is obtained by adding the correction to the base precoder and normalizing the sum to satisfy the transmit power constraint as
\begin{align}\label{eq:corr}
	\mathbf{V} = \sqrt{P}\, \frac{\mathbf{V}_{\mathrm{RZF}} + \Delta\mathbf{V}}{\|\mathbf{V}_{\mathrm{RZF}} + \Delta\mathbf{V}\|_F}.
\end{align}

\subsection{Joint Learning with Separate Loss Functions}\label{sec:training}
The learned parameters of the proposed scheme are the pilot signal $\mathbf{X}$, the DNN parameters $\{\psi_k\}_{k=1}^{K}$ at the users, and the DNN parameters $\phi$ at the BS.
They are learned simultaneously through two tasks with disjoint parameters.
The channel proxy estimation task learns $\mathbf{X}$ and $\{\psi_k\}_{k=1}^{K}$ in a supervised manner, and the precoder residual correction task learns $\phi$ in an unsupervised manner.

For the channel proxy estimation task, the training labels are computed from the channel realizations.
The label of $f_{\psi_k}$ is the normalized beamforming gain of the candidate directions, i.e., $p_k(i) = |\mathbf{a}(\vartheta_i)\herm \mathbf{h}_k|^2 / \sum_{i'=1}^{G} |\mathbf{a}(\vartheta_{i'})\herm \mathbf{h}_k|^2$ for $i = 1, \dots, G$.
Its estimate is the softmax of the scores in \eqref{eq:score}, i.e., $\hat{p}_k(i) = e^{U_k(\vartheta_i)} / \sum_{i'=1}^{G} e^{U_k(\vartheta_{i'})}$.
Since the softmax preserves the ordering of the scores, the learned candidate in~\eqref{eq:peak} is the maximizer of $\hat p_k(i)$.
The loss function of the direction estimation is the cross-entropy between the labels and their estimates, which can be expressed as
\begin{align}\label{eq:loss_ue}
	\mathcal{L}_{\mathrm{dir}}\big(\{\psi_k\}_{k=1}^{K}, \mathbf{X}\big) = -\frac{1}{K}\sum_{k=1}^{K} \sum_{i=1}^{G} p_k(i) \ln \hat{p}_k(i),
\end{align}
where $\hat{p}_k(i)$ depends on $\psi_k$ through the DNN and on $\mathbf{X}$ through its input $\mathbf{y}_k$ in \eqref{eq:train}.

The residual correction task requires no target labels, and its loss is the negative sum rate,
\begin{align}\label{eq:loss_bs}
	\mathcal{L}_{\mathrm{cor}}(\phi) = -\sum_{k=1}^{K} R_k.
\end{align}

The parameters of both tasks are learned simultaneously by minimizing \eqref{eq:loss_ue} and \eqref{eq:loss_bs} over mini-batches of channel realizations using a stochastic-gradient optimizer.
Note that this differs from \cite{Sohrabi2021,Carpi2023,Chen2026a}, where the pilots, the feedback function of each user, and the precoder at the BS are learned end to end with a single loss function.
In these designs, the feedback is a learned discrete latent representation that is constrained by the feedback budget, and end-to-end training requires approximating the gradient through the quantization operation using the ST estimator \cite{Chung2017} or an additive-noise relaxation \cite{Balle2017}.
Thus, the learning processes in~\cite{Sohrabi2021,Carpi2023,Chen2026a} suffer from biased gradients in the modules associated with finite-rate feedback.
In our scheme, the feedback bits are the quantization indices of prescribed physical quantities, and the user- and BS-side DNNs are trained with separate loss functions. Hence, no gradient needs to be propagated through the discrete feedback interface.

\section{Simulation Results}\label{sec:results}

We evaluate the proposed approach under the setup of \cite{Sohrabi2021,Carpi2023,Chen2026a}.
We consider $M=64$, $K=2$, and $L=8$, with i.i.d.\ complex channel gain coefficients $\mathcal{CN}(0,1)$ and angles of departure distributed uniformly over $[-30^\circ, 30^\circ]$.
The SNR is defined as $P/\sigma^2$ and is the same in the downlink training and data transmission phases.
For the proposed scheme, we set $\theta_{\max} = 30^\circ$, $[A_{\min}, A_{\max}] = [-3, 1]$, $G = 2^{10}$, and $\beta = K/M$ in \eqref{eq:rzf}.
The bit allocation among the four feedback indices for each feedback budget $B$.
Unless otherwise specified, we set the SNR to 10~dB and the feedback budget to $B=20$ bits per user. 

We focus the comparison on the end-to-end deep learning designs in \cite{Sohrabi2021,Carpi2023,Chen2026a}, which have been shown to outperform the classical baselines considered therein.
In all learning-based baselines listed below, the pilots and the user- and BS-side DNNs are learned jointly end to end, with the sum rate as the objective unless stated otherwise.
The considered baselines are as follows.
\begin{itemize}
	\item \textbf{PCSIT-RZF}:
	RZF precoding under the assumption of perfect CSIT, which serves as a reference for the sum rate without feedback limitations.
	\item \textbf{ASA-ST}~\cite{Sohrabi2021}:
	The user-side DNN output is binarized by a sign function to generate the $B$ feedback bits, and the gradient of the sign function is approximated by that of a sigmoid function with an increasing slope.
	The BS-side DNN then maps the $K$ feedback messages directly to the precoding matrix.
	\item \textbf{Entropy Coding}~\cite{Carpi2023}:
	The user-side DNN outputs are quantized to integers and compressed by an entropy coder, and the quantization is relaxed by additive noise during learning.
	The BS-side DNN maps the decoded feedback to the precoding matrix.
	\item \textbf{VQ-VAE}~\cite{Chen2026a}:
	The user-side DNN output is replaced by the nearest vector of a learned finite set, and the index of this vector is fed back.
	The gradient through this vector quantization is approximated by the ST estimator during learning.
	\item \textbf{DNN-CE}: 
	A channel reconstruction-oriented design using the same feedback mechanism as ASA-ST.	
	The pilots and the user- and BS-side DNNs are trained to minimize the normalized mean-squared error of the reconstructed channels.  
	The BS then computes an RZF precoder from the reconstructed channels.
\end{itemize}

The DNNs in all learning-based schemes are fully connected and have three hidden layers. The user-side DNNs contain 1024, 512, and 256 neurons, whereas the BS-side DNNs contain 1024, 512, and 512 neurons, as in~\cite{Sohrabi2021}.
Every hidden layer is followed by rectified linear unit (ReLU) activation and batch normalization.
All schemes are trained for $3 \times 10^4$ epochs using the Adam optimizer with a mini-batch size of 1024.
The learning rate of the DNN weights starts at $10^{-3}$ and decays exponentially.
The average sum rate performance is evaluated on a test set of $10^4$ channel realizations.
To ensure a fair comparison, the proposed scheme and all baselines use the same hidden-layer dimensions, optimizer, number of learning iterations, mini-batch size, and test set.
The DNNs are trained and evaluated on a computer with an NVIDIA RTX 3500 Ada Laptop GPU and an Intel Core i9-14900HX CPU using PyTorch 2.3.

\begin{figure}[!ht]
	\centering
	\includegraphics[width=0.8\columnwidth]{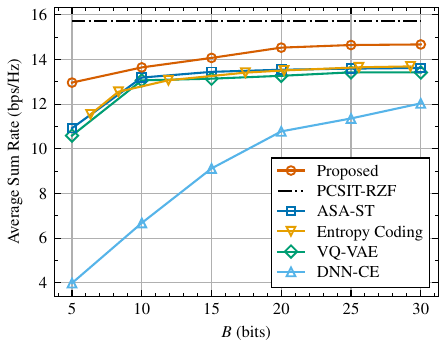}
	\caption{Average sum rate versus the number of feedback bits per user.}
	\label{fig:bits}
\end{figure}

We first evaluate the proposed scheme under different feedback budgets.
\figref{fig:bits} depicts the average sum rate as the number of feedback bits per user varies from $B=5$ to $B=30$ at $\mathrm{SNR}=10$~dB.
It is clear that the sum rate of every limited-feedback scheme increases with $B$, since more feedback bits convey more information about the channels.
The proposed scheme achieves the highest sum rate for every considered $B$, and its gain is largest when the feedback budget is small.
In particular, for $B = 5$, it outperforms all learning-based baselines by at least 12.3\%.
When $B = 30$, the proposed scheme maintains a gain of at least 7.2\% over the best of the considered finite-rate feedback baselines.
Consistent with \cite{Sohrabi2021,Carpi2023}, DNN-CE performs substantially worse than the precoding-oriented designs, since minimizing the channel reconstruction error does not guarantee a high sum rate under a limited feedback budget.
These results indicate that the proposed physically interpretable feedback representation uses the available budget more efficiently than the considered learned discrete representations, which is advantageous for FDD systems with finite-rate feedback.

\begin{figure}[!ht]
	\centering
	\includegraphics[width=0.8\columnwidth]{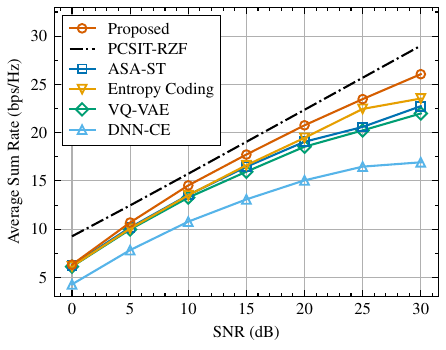}
	\caption{Average sum rate versus the SNR.}
	\label{fig:snr}
\end{figure}

We further evaluate the proposed scheme over a wide range of SNRs.
\figref{fig:snr} illustrates the average sum rate as the SNR varies from 0 to 30~dB for $B=20$.
It can be observed that the sum rate of every scheme increases with the SNR.
The proposed scheme achieves the highest sum rate among the finite-rate feedback schemes at every SNR.
The gap between the proposed scheme and the baselines generally grows with the SNR and reaches at least 2.52~bps/Hz at $\mathrm{SNR}=30$~dB.
The proposed scheme achieves 85.8\% and 89.8\% of the sum rate of PCSIT-RZF at $\mathrm{SNR}=5$~dB and $\mathrm{SNR}=30$~dB, respectively.
This result shows that combining physically structured feedback with mathematical model-based RZF precoding and learning-based residual correction, while avoiding surrogate gradients through the discrete feedback interface, is more effective than the considered end-to-end designs across the evaluated SNR range.
Overall, the proposed scheme yields consistent gains across the considered feedback budgets and SNRs. 

\begin{table}[!ht]
	\centering
	\caption{Average inference time per channel realization (milliseconds)}
	\label{tab:time}
	\begin{tabular}{lccc}
		\hline
		Scheme & User side & BS side & Total \\
		\hline
		Proposed & 0.57 & 0.69 & 1.26 \\
		ASA-ST & 0.24 & 0.32 & 0.56 \\
		Entropy Coding & 0.21 & 0.30 & 0.51 \\
		VQ-VAE & 0.41 & 0.54 & 0.95 \\
		DNN-CE & 0.24 & 0.46 & 0.70 \\
		\hline
	\end{tabular}
\end{table}
{
Table~\ref{tab:time} compares the average inference time per channel realization of the considered schemes.
The proposed scheme requires more time than the learning-based baselines, since its LS estimation at the users and its RZF precoding at the BS consist of more computing operations.
This additional inference time is a modest cost for the sum-rate gains shown in Figs.~\ref{fig:bits} and~\ref{fig:snr}.}

\section{Conclusion}\label{sec:conclusion}
This paper presented a feedback and precoding scheme for FDD massive MIMO that combines established finite-rate feedback and precoding methods with deep learning.
The proposed scheme uses a physically interpretable feedback representation to construct channel proxies and an RZF precoder at the BS, while two DNNs are used selectively: one to identify an initial channel direction from the received pilots at each user, and the other to learn a residual correction to the RZF precoder at the BS.
Since the two learning tasks are trained with separate loss functions, no gradient is passed through the feedback bits.
Under the simulation setup used by the end-to-end learning-based baselines, the proposed scheme achieved a higher sum rate than all finite-rate feedback baselines across every tested feedback budget and SNR, with the largest gains under limited feedback.
These results demonstrate the potential of combining mathematical model-based MIMO structure with deep learning applied only where needed, rather than learning the entire feedback and precoding chain end to end.

\bibliographystyle{IEEEtran}
\bibliography{IEEEabrv,hokie-HD}
\end{document}